\documentclass[%
 aip,
 amsmath,amssymb,
 reprint,%
]{revtex4-1}

\usepackage{graphicx}
\usepackage{dcolumn}
\usepackage{bm}

\usepackage[utf8]{inputenc}
\usepackage[T1]{fontenc}
\usepackage{mathptmx}
\usepackage{etoolbox}
\usepackage{hyperref}
\usepackage{orcidlink}

\makeatletter
\def\@email#1#2{%
 \endgroup
 \patchcmd{\titleblock@produce}
  {\frontmatter@RRAPformat}
  {\frontmatter@RRAPformat{\produce@RRAP{*#1\href{mailto:#2}{#2}}}\frontmatter@RRAPformat}
  {}{}
}%
\makeatother

\begin{document}

\preprint{AIP/123-QED}

\title[Controlled fabrication of nano-aperture arrays for superfluid helium weak-link devices]
{Controlled fabrication of nano-aperture arrays for superfluid helium weak-link devices}

\author{Petro Danylchenko\orcidlink{0009-0008-5956-3410}}
\email{petrdanil1997@gmail.com}
\affiliation{
Faculty of Mathematics and Physics, Charles University, Prague, 121 16, Czech Republic
}

\author{\v{S}imon Midlik\orcidlink{0000-0001-8325-1574}}
\affiliation{
Faculty of Mathematics and Physics, Charles University, Prague, 121 16, Czech Republic
}

\author{Tom\text{á}\v{s} \v{S}amo\v{r}il\orcidlink{0000-0003-4658-7655}}
\affiliation{
CEITEC, Brno University of Technology, Brno, Czech Republic
}
\affiliation{
Faculty of Mechanical Engineering, Brno University of Technology, Brno, Czech Republic
}

\author{Andrei-Nicolae Gheorghe}
\affiliation{
Faculty of Mathematics and Physics, Charles University, Prague, 121 16, Czech Republic
}

\author{Stanislav Hara\v{s}ta}
\affiliation{
Faculty of Mathematics and Physics, Charles University, Prague, 121 16, Czech Republic
}

\author{David Schmoranzer\orcidlink{0000-0001-9334-2453}}
\affiliation{
Faculty of Mathematics and Physics, Charles University, Prague, 121 16, Czech Republic
}

\date{\today}

\begin{abstract}
Observation of Josephson oscillations near the $\lambda$-transition temperature in superfluid $^4$He requires aperture sizes comparable to the helium healing length of the order of several nm. In this work, we present the fabrication of free-standing Si$_3$N$_4$ films with nano-aperture arrays for future use in superfluid quantum interference experiments. The fabrication process combines photolithography, plasma etching, anisotropic KOH etching of Si wafers, and focused ion beam (FIB) milling of apertures with diameters in the range of 25--80~nm. Particular attention is devoted to two main fabrication challenges: the formation of mechanically stable free-standing Si$_3$N$_4$ films during KOH etching and the precise control of aperture size and shape during FIB processing. We show how the silicon etch rate decreases due to limited mass transport inside the deepening pyramidal cavities, leading to non-linear final window dimensions. We also analyze how the FIB milling process shifts away from a sharp cylindrical puncture regime over time. The developed fabrication approach enables reproducible production of nano-aperture arrays suitable for studies of Josephson oscillations and phase-slip phenomena in superfluid helium systems.
\end{abstract}

\maketitle

\section{Introduction}

Nanopores and free-standing thin-film structures are increasingly important in applications where transport, interactions, or mechanical behaviour are governed by nanoscale dimensions. In biological systems, nanoporous membranes enable the detection, separation, and transport of biomolecules, including DNA and proteins~\cite{Bio1,Bio2}. In chemistry, nanoscale pores provide opportunities for selective molecular transport and separation processes~\cite{Chem1,Chem2}. In low-temperature physics, precisely controlled nanoscale apertures offer a route to studying coherent quantum transport in superfluid helium. Despite their broad applicability, the fabrication of such structures remains challenging, particularly when mechanically stable, free-standing films with well-defined aperture dimensions are required.

In the present work, silicon is used as the supporting substrate because of its wide availability and compatibility with established semiconductor micromachining techniques. A thin silicon nitride (Si$_3$N$_4$) film serves as the structural layer, combining mechanical stability with resistance to alkaline etchants used during substrate removal. In addition to these fabrication-related advantages, Si$_3$N$_4$ is particularly suitable for cryogenic mechanical applications, where minimising energy dissipation is essential. For example, Bereyhi et al.~\cite{Bereyhi2022} demonstrated hierarchical tensile Si$_3$N$_4$ nanomechanical resonators with quality factors reaching $1.1\times10^9$ at 6~K, corresponding to exceptionally low mechanical energy losses. They also reported suspended Si$_3$N$_4$ structures exhibiting ultralow mechanical dissipation. These results demonstrate the potential of silicon nitride as a material for mechanically stable, low-loss structures operating at cryogenic temperatures.

The fabrication of free-standing Si$_3$N$_4$ film from silicon substrates involves two principal nanofabrication challenges: the anisotropic removal of bulk silicon by wet chemical etching and the subsequent formation of nanoscale apertures in the free-standed film. In the present approach, these processes are performed using hot potassium hydroxide (KOH) solution and Ga$^+$ FIB milling, respectively.

\subsection{Nanofabrication of free-standing Si$_3$N$_4$ films and nanoscale apertures}

Anisotropic wet etching of crystalline silicon is a well-established technique for bulk micromachining and the fabrication of suspended MEMS structures. The etch rate depends strongly on the crystallographic orientation, KOH concentration, solution temperature, and the presence of additives or agitation ~\cite{Pal}. In Si(100) substrates, the much lower etch rate of the (111) planes results in characteristic inclined sidewalls, which define the shape of the etched cavities. A thin Si$_3$N$_4$ layer serves as a protective mask during KOH etching, allowing the silicon underneath to be removed while the nitride layer remains intact. The influence of process conditions on silicon etching has been investigated in several studies. Gislason et al.~\cite{Gislason} demonstrated an optical method for monitoring the remaining silicon thickness during KOH etching without damaging the sample. Their experiments used p-type Si(100) wafers with an initial thickness of $230\pm25~\mu$m and a 50 wt\% KOH solution at 90~$^\circ$C. The optical transmission was compared with cross-sectional SEM measurements for silicon layers in the micrometer thickness range. As will be discussed later, controlling the remaining silicon thickness is also important in our fabrication process, as it determines the final geometry of the etched structure. The effects of temperature and stirring on the etching rates and surface morphology of different silicon crystallographic planes in KOH solutions containing Triton X-100 were investigated in Ref.~\onlinecite{Rola}. The results showed that both parameters can influence the etching process and the relative etch rates of different planes. For example, at 80~$^\circ$C, the reported ratio $R_{(100)}/R_{(110)}$ was 1.817 without stirring and 1.305 with stirring. 

FIB milling is a versatile technique for producing nanoscale apertures in thin dielectric films. In particular, FIB systems equipped with a Ga$^+$ liquid metal ion source (LMIS) allow direct drilling of Si$_3$N$_4$ films, with the final aperture geometry depending on the ion energy, beam current, irradiation dose, exposure time, and film thickness. Previous studies have demonstrated the fabrication of nanopores and nanopore arrays by combining FIB milling with additional deposition steps to further reduce and control the aperture dimensions~\cite{Yue,Zhou}. However, obtaining pores with well-defined and reproducible geometries remains challenging, since the milling process involves several interacting factors.

The evolution of nanopore geometry during Ga$^+$ FIB milling of composite silicon nitride structures was investigated in Ref.~\onlinecite{Furjes}. The experiments were performed using 30~keV ions with beam currents of 5 and 10~pA. The results showed that the pore diameter and shape change continuously during irradiation and depend on the film thickness, material composition, and milling conditions. An important stage in this process is the moment when the ion beam first penetrates the film, called the transfixion event. The subsequent evolution of the pore diameter was related to the Gaussian-like intensity profile of the ion beam. The study also showed that electrical charging of the dielectric film can defocus the ion beam and distort the resulting pore geometry. By introducing an additional metal layer and electrically grounding it during milling, the author improved the reproducibility of the process and reduced the variation of the pore diameter to approximately 5~nm.

Another important aspect of FIB milling is the shape of the resulting aperture through the film thickness. Patterson et al.~\cite{Patterson} demonstrated that Ga$^+$-milled nanopores in Si$_3$N$_4$ and W/Si$_3$N $_4$ films typically have a nearly conical geometry, with a diameter smaller on the exit side than on the entrance side. Using a 30~keV Ga$^+$ beam and a detector positioned behind the sample, they monitored the particles passing through the film during irradiation. This approach allowed them to control the breakthrough process and reproducibly fabricate pores with exit diameters between 18 and 100~nm. Their results highlight the importance of considering the pore geometry on both sides of the film rather than relying only on its apparent diameter in a top-view image.

The effects of FIB milling are not limited to material removal. During ion bombardment, sputtered atoms can redeposit on the surrounding surfaces and on the walls of the milled structures. De Winter and Mulders~\cite{DeWinter} experimentally investigated this process during Ga$^+$ FIB milling and demonstrated that material removed from the bottom of an aperture can redeposit on its opposite side. Numerical studies further showed that redeposition can modify the geometry of milled structures, resulting in inclined sidewalls and a reduced effective milling rate~\cite{Redeposition}.

The possibilities of ion-beam processing extend even further, as demonstrated by Xia and Notte~\cite{XiaNotte}. They fabricated three-dimensional nano-kirigami structures from thin Si$_3$N$_4$ films by combining He$^+$ or Ne$^+$ ion-beam milling with subsequent Ga$^+$ irradiation. The Ga$^+$ exposure induced controlled bending of the structures, with the bending angle depending on the irradiation dose. Although such complex structures are beyond the scope of the present work, this study demonstrates the wide range of nanostructures that can be produced using focused ion beam techniques.

These studies illustrate both the challenges and the possibilities of FIB-based nanofabrication. In the present work, we use Ga$^+$ FIB milling to produce nanoscale apertures in free-standing Si$_3$N$_4$ films, focusing on the control of aperture dimensions and the reproducibility of the fabrication process.

\subsection{Superfluid weak links: physical principles and experimental context}

Macroscopic quantum systems such as superfluid helium may exhibit coherent oscillatory phenomena when two quantum reservoirs are weakly coupled. In superconducting Josephson junctions, this coupling is typically achieved either by a thin insulating barrier (SIS junction)~\cite{Likharev}, a normal metal barrier (SNS junction)~\cite{Likharev}, or by a superconducting microbridge (Dayem bridge) with dimensions comparable to the superconducting coherence length~\cite{Dayem}. Such weak links enable coherent tunnelling of Cooper pairs and generate an electrical current. A superfluid weak link is conceptually similar to a superconducting microbridge: two volumes of superfluid helium are connected through a narrow constriction, allowing coherent mass transport of helium atoms.

The healing length $\xi$ characterizes the spatial scale over which the superfluid order parameter recovers from a disturbance. In a weak link, it determines the conditions for maintaining quantum coherence across the constriction connecting two helium reservoirs. The healing length of superfluid $^4$He is given by $\xi = 0.3~\mathrm{nm}/(1-T/T_{\lambda})^{0.67}$, where $T_{\lambda}=2.1768$~K denotes the superfluid transition temperature~\cite{Henkel}. To form a weak link, at least one transverse dimension $d$ of the constriction must be comparable to the healing length $\xi$. The coupling regime is determined by the ratio $\xi/d$, where $d$ is the characteristic aperture size. For $\xi/d \sim 1$, the system enters the weak-coupling Josephson regime, where oscillatory superfluid mass transport can occur with a sinusoidal character~\cite{Sukhatme}. In contrast, for $\xi/d \ll 1$, the two helium reservoirs become strongly coupled and phase-slip oscillations dominate the dynamics~\cite{HoskinsonNat}.

The dynamics of superfluid weak links can be described using models developed for superconducting weak links. In the Deaver--Pierce model~\cite{DeaverPierce}, the hydrodynamic kinetic energy is analogous to the electrical inductance in a superconducting circuit. Depending on the ratio between parasitic and Josephson inductance, different dynamical regimes can occur, ranging from coherent Josephson oscillations to phase-slip-dominated behavior~\cite{Hoskinson2005}. Different weak-link geometries have been investigated in superfluid helium systems, including slit-like apertures~\cite{Varoquaux1987,Avenel} and arrays of nanoscale apertures~\cite{HoskinsonNat,SatoPRB,Zhao}. Aperture arrays are of particular interest because theoretical studies suggest the emergence of collective quantum coherent behavior while simultaneously increasing the measurable signal compared with a single weak link due to the larger effective open area~\cite{Pekker,SatoSimulations}.

The measurement volume contains a flexible diaphragm, an electrode, and a heater. Superfluid flow is generated by establishing a chemical potential difference between the two reservoirs. This difference may result from either a pressure gradient or a temperature gradient and is given by $\Delta\mu = m_4 (\Delta P/\rho - s\Delta T)$, where $\rho$ is the fluid density, $s$ is the specific entropy, and $\Delta P$ and $\Delta T$ are the pressure and temperature differences between the reservoirs~\cite{Tilley}. As described in Ref.~\onlinecite{Packard}, the resulting superflow causes the flexible metal-coated diaphragm to oscillate at the Josephson frequency $f_J = \Delta\mu/h$. An electrode positioned above the diaphragm detects its displacement electrically. The measured diaphragm motion can then be used to estimate the superfluid helium mass flow through the weak link.

At temperatures that can be maintained stably in conventional cryogenic laboratories, the healing length of superfluid helium ranges from approximately 0.3 to 70~nm. This sets the relevant size scale for weak-link apertures and makes their fabrication a nanofabrication problem. Modern FIB techniques can produce apertures within this size range~\cite{Wang}, making them suitable for the fabrication of Superfluid Helium Quantum Interference Device (SHeQUID). However, observing Josephson oscillations in superfluid helium through apertures of approximately 50~nm remains difficult. It requires sub-microkelvin temperature stability below the $\lambda$-transition~\cite{Sukhatme,HoskinsonPRB}. In addition, the resulting superfluid mass currents are very small, producing diaphragm displacements that are difficult to detect. For these reasons, many experiments with superfluid weak links operate in the synchronous phase-slip regime rather than in the pure Josephson regime. In such experiments, the total effective open area of an aperture array is an important design parameter. Determines the amount of superfluid transported through the array and affects the hydrodynamic inductance and amplitude of the measurable signal.

One of the pioneering phase-slip experiments by Varoquaux et al.~\cite{Varoquaux1987} demonstrated that superfluid mass flow can induce deflections of approximately 1~nm in a 7.5~$\mu$m-thick aluminized Kapton membrane. These measurements were performed at approximately 12~mK under saturated vapour pressure conditions using a slit aperture fabricated in a nickel microfoil by FIB processing~\cite{Sudraud}.

Subsequent experiments employing nanoscale aperture arrays demonstrated signatures of collective quantum behavior in weak-link systems. In Ref.~\onlinecite{SatoPRB}, an array of 4225 apertures fabricated in a 50~nm-thick $\text{Si}_3\text{N}_4$ film was investigated. The fabrication procedure, originally reported in Ref.~\onlinecite{Amar}, relied on electron-beam lithography. Mass-flow amplitudes reaching approximately $10^{-10}$~kg/s during phase slips were observed at selected oscillation frequencies. Similarly, Zhao et al.~\cite{Zhao} investigated aperture arrays and reported Josephson oscillations at frequencies around 200~Hz, accompanied by membrane deflections of up to approximately 3~nm and an estimated oscillating superfluid mass-flow rate on the order of $10^{-8}$~kg/s.

\section{Device Fabrication}

The fabrication process is summarized in Fig.~1 . All processing steps were carried out at CEITEC, Brno University of Technology. The process flow was adapted from Ref.~\onlinecite{Amar} for the fabrication of free-standing low-stress $\text{Si}_3\text{N}_4$ films with aperture arrays. As starting substrates were used a commercially available p-type (boron-doped), double-side polished Si(100) wafers with a thickness of $380 \pm 15\ \mu\text{m}$, coated on both sides with $50 \pm 5\text{ nm}$ LPCVD $\text{Si}_3\text{N}_4$.

\begin{figure}[htbp]
    \centering
    \includegraphics[width=0.45\textwidth]{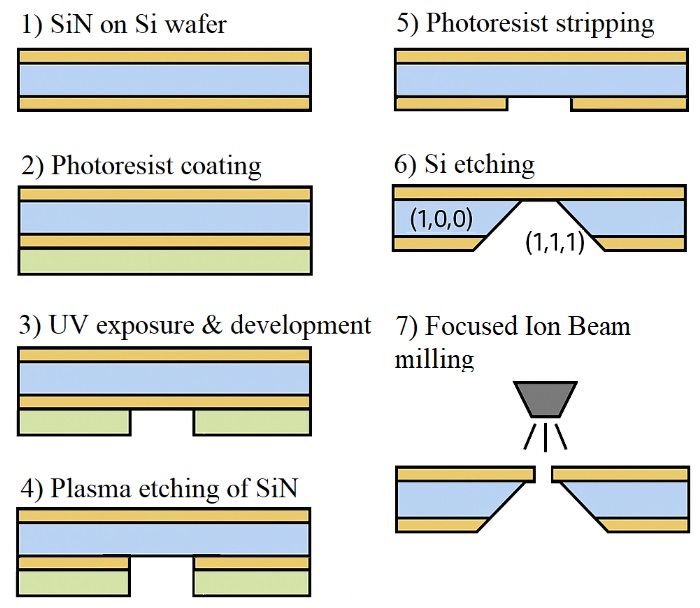}
    \caption{Workflow for the fabrication of nano-aperture arrays in a free-standing $\text{Si}_3\text{N}_4$ film, including photolithography, wet chemical etching, and final FIB milling.}
    \label{fig:process_flow}
\end{figure}

Prior to cleanroom processing, 4-inch wafers were diced into $7 \times 7~\text{mm}^2$ chips. The initial chips contained multiple square windows with side lengths ranging from 360 to 900~$\mu$m in steps of 40~$\mu$m. Several windows with different dimensions were included on each chip to compare their fabrication and identify a suitable initial window size. Based on these preliminary tests, a narrower range of window dimensions was investigated in a subsequent fabrication iteration, as discussed in Section Results and Discussion. The final chip designs contained either one or three suspended Si$_3$N$_4$ films. The two configurations were intended to investigate aperture arrays with different total effective open areas and to explore conditions potentially favorable for synchronous mass-current behavior predicted theoretically in Ref.~\onlinecite{Pekker}.

Before photolithography, the substrates were treated with hexamethyldisilazane (HMDS) vapor to improve photoresist adhesion. One side of the wafer was spin-coated with AZ1518 photoresist ($\sim$2~$\mu$m thickness) at 4000~rpm for 2~minutes, followed by a soft bake at 100~\textdegree\text{C} for 1~minute. The samples were then exposed using an ML3 Baby Microwriter with an exposure dose of 85~mJ/cm$^2$. The pattern consisted of squares aligned parallel to the wafer flat, which is necessary for the etching to follow the (111) silicon planes. A post-exposure bake was performed at 100~\textdegree\text{C} for 1~minute, followed by development in AZ 726 MIF developer solution. After development, a final hard-bake step was carried out on a hotplate at 110~\textdegree\text{C} for 1~minute to cross-link and stabilize the photoresist matrix.

The next step was devoted to making the window in the $\text{Si}_3\text{N}_4$ layer using reactive ion etching (RIE) in $\text{CHF}_3/\text{O}_2$ plasma (PlasmaPro 80, Oxford Instruments). The process was performed at an RF power of 150~W, with a DC self-bias of 400~V, using gas flow rates of 50~sccm for $\text{CHF}_3$ and 3.0~sccm for $\text{O}_2$, for 3~minutes, resulting in an etch rate of approximately 30~nm/min as measured using a Bruker Dektak XT profilometer. After etching, the remaining photoresist was removed using acetone and isopropanol, followed by rinsing in distilled water.

Bulk silicon etching was performed in a 15~wt.\% aqueous KOH solution prepared from potassium hydroxide flakes (PENTA, Czech Republic, product No. 15540-31000) to form free-standing $\text{Si}_3\text{N}_4$ films. The solution was held in a plastic chemical-resistant container placed in a water bath inside a fume hood. The bath temperature was maintained at approximately $80 \pm 4~^\circ$C. The solution was not stirred during etching, as stirring can affect the etching rates of different crystallographic planes and the resulting surface morphology~\cite{Rola}. In our case, avoiding stirring was also important to reduce the risk of mechanical damage or rupture of the thin suspended $\text{Si}_3\text{N}_4$ film. The initial average etch rate was approximately $1~\mu$m/min. However, as discussed in the following, the etching process exhibits a nontrivial behavior that complicates precise control of the formation of the free-standing $\text{Si}_3\text{N}_4$ film. Following KOH etching, the resulting structures were characterized using scanning electron microscopy (SEM; TESCAN LYRA3 FIB-SEM) and optical microscopy.

Nano-apertures were fabricated using the FIB system integrated within the TESCAN LYRA3 platform. The instrument employs a $\text{Ga}^+$ liquid-metal ion source operating at accelerating voltages up to 30~kV, with probe currents ranging from 1~pA to 40~nA. In the present work, aperture milling was performed at an accelerating voltage of 30~kV using a probe current of approximately 1~pA, corresponding to the lowest available current. This low current was selected to minimize the lateral extent of the milled region and enable the fabrication of apertures with the smallest possible dimensions. A similar low-current approach was used by Patterson et al.~\cite{Patterson}, who demonstrated direct drilling of nanoscale apertures in Si$_3$N$_4$ and W/Si$_3$N$_4$ films using a 30~keV Ga$^+$ beam. Although their samples included tungsten-coated structures, their results provide a relevant reference for low-current FIB milling of thin films. For the FIB milling process, the sample stage was tilted at 55$^\circ$, and the chips were mounted between two parallel carbon adhesive conductive tapes.

Following FIB processing, the fabricated nano-apertures were first characterized in situ by SEM within the TESCAN LYRA3 system and subsequently imaged using a TESCAN MIRA3 SEM, enabling examination in multiple detection modes. High-magnification SEM imaging of the released apertures was performed at an accelerating voltage of 30 kV to accurately assess the aperture geometry and overall fabrication quality.

\section{Results and Discussion}

The main challenges in the fabrication process were the anisotropic etching of silicon in KOH and the subsequent FIB milling of nano-apertures in thin $\text{Si}_3\text{N}_4$ films. These two steps required careful optimization to obtain stable, free-standing films and well-defined apertures with controlled dimensions. The following sections discuss these challenges and the corresponding experimental results in the same order as the fabrication process.

The anisotropic etching of Si(100) in KOH solutions has been extensively studied. It is well established that this process results in the formation of inverted pyramidal cavities with sidewalls corresponding to the crystallographic planes (111), inclined at $54.74^{\circ}$ relative to the wafer surface~\cite{Pal}. Therefore, the dimensions of the backside lithographic windows must be carefully selected to obtain free-standing $\text{Si}_3\text{N}_4$ films. Large windows increase the risk of film rupture during wet processing due to hydrostatic pressure and mechanical stress, whereas sufficiently large final film areas are needed to accommodate extended nano-aperture arrays and increase the measurable signal from coherent superfluid flow. To find a suitable geometry, a sequential experimental approach was used. In the first iteration, a coarse array of backside windows with dimensions ranging approximately from 400 to $900~\mu$m, in steps of $40~\mu$m, was fabricated. This allowed us to establish the relationship between the initial window dimensions and the resulting free-standing $\text{Si}_3\text{N}_4$ film dimensions.

\begin{figure}[htbp]
    \centering
    
    \includegraphics[width=0.225\textwidth]{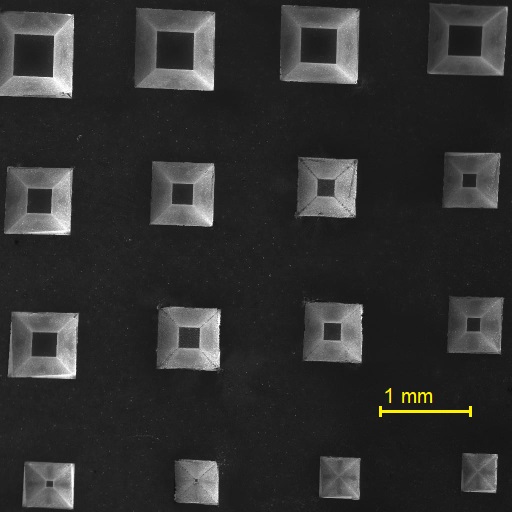}
    \hspace{0.01\textwidth} 
    \includegraphics[width=0.225\textwidth]{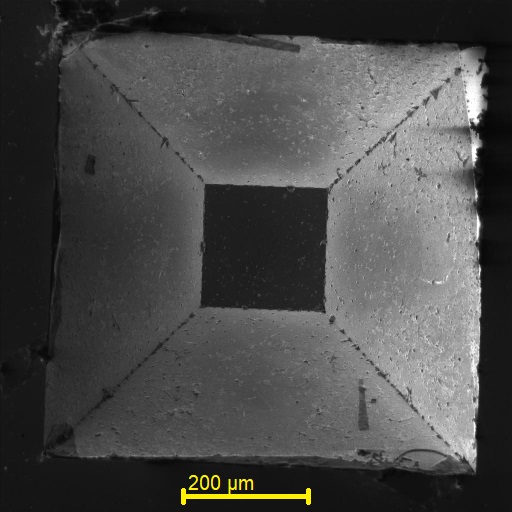}    
    \par\vspace{0.1cm}    
    \includegraphics[width=0.48\textwidth]{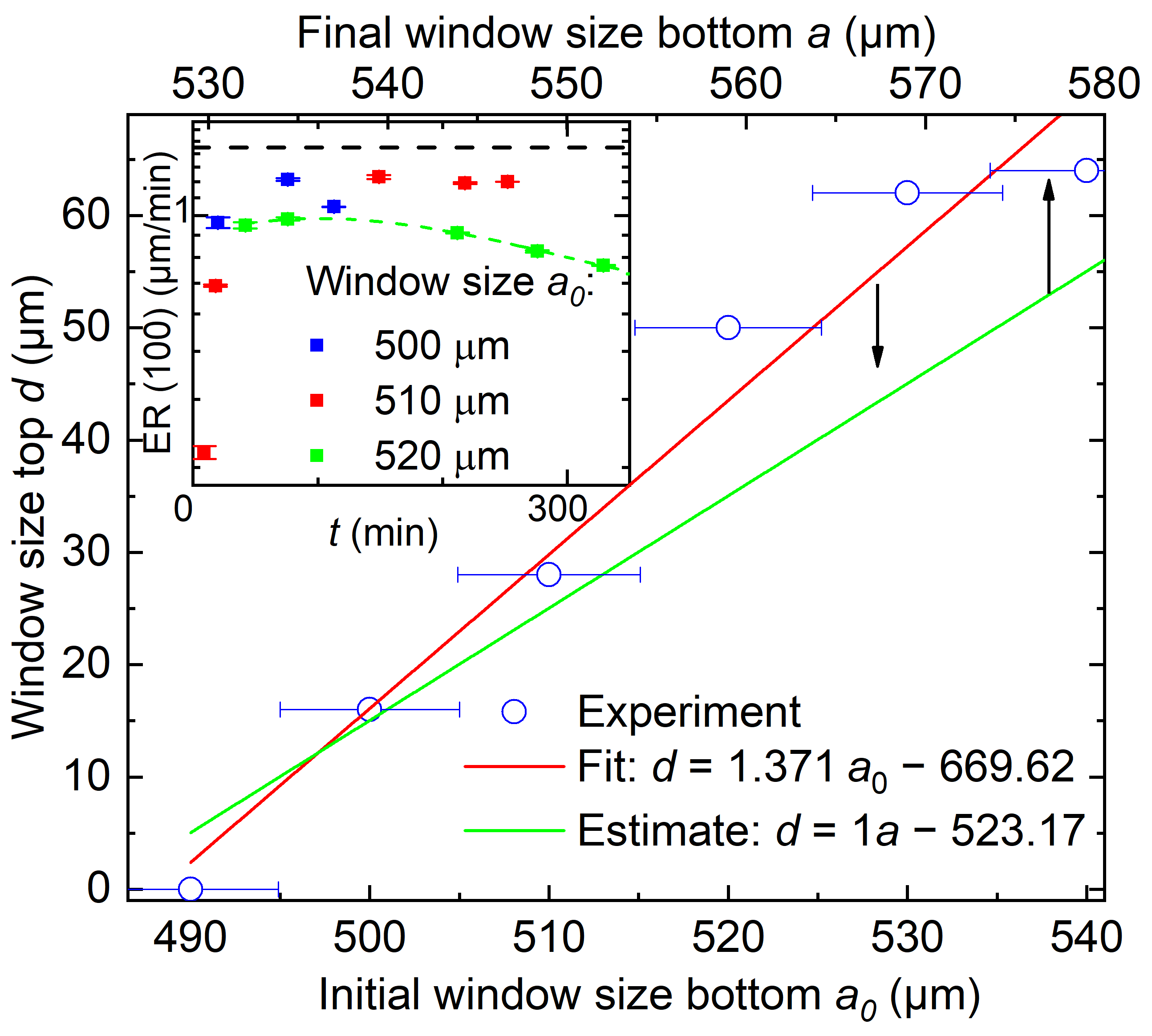}
    
    \caption{Characterization of the anisotropic KOH etching of Si(100) wafers (15\% KOH, temperature 80~$^{\circ}$C). Top Left: Representative SEM micrograph (top view, SE mode, 5~kV) of the backside showcasing various window sizes after 9 hours in KOH etching. Top Right: Detailed SEM micrograph of a single etched window. Bottom: Graph showing the final top window size $d$ as a function of the initial bottom window size $a_0$ (bottom x-axis). The corresponding final bottom window size $a$, measured after the 13-hour KOH etching process, is shown on the top x-axis. The error bars indicate an estimated measurement uncertainty of approximately 1\% in the measured window dimensions. Inset: Silicon etch rate as a function of time for different initial backside window sizes. The dashed black line represents the nominal etch rate of 1.5~$\mu$m/min reported by Pal et al.~\cite{Pal}, while the polynomial fit to the experimental data is shown as a dashed green line.}
    \label{fig:koh_characterization}
\end{figure}

According to literature data, the expected silicon etch rate in 15~wt.\% KOH at $80~^\circ$C is approximately $1.5~\mu$m/min in the (100) direction~\cite{Pal}, whereas the etch rate in the (111) direction is much lower, approximately $0.02~\mu$m/min~\cite{Yue2025}. Although the latter is considerably smaller, it can still affect the final window geometry during prolonged etching. Based on the literature value for the (100) direction, a simple estimate gives an etching time of approximately 4--5~h for a $380~\mu$m thick wafer. However, the experimentally observed etching kinetics differed from this linear estimate, as shown in Fig.~\ref{fig:koh_characterization} (bottom inset). As the inverted pyramidal cavities became deeper, the transport of fresh etchant to the etching front and the removal of reaction products became increasingly restricted.

To investigate this behaviour, the etch depth was measured using a Bruker Dektak XT profilometer for initial window dimensions of 500, 510, and $520~\mu$m. Measurements were performed at etching times between 20 and 300~min (see the inset of Fig.~\ref{fig:koh_characterization}, bottom). Between measurements, the samples were removed from the KOH solution and dried using a nitrogen ($\text{N}_2$) gas flow. Exposure to air could result in the formation of a thin native silicon oxide ($\text{SiO}_2$) layer, which had to be removed during subsequent immersion in KOH before silicon etching could proceed. This effect may account for the lower apparent etch rates observed at shorter etching times. The solution was not mechanically stirred; mass transport within the cavities was governed by diffusion and natural convection, with additional fluid motion caused by the continuous evolution of hydrogen gas bubbles. At larger etch depths, profilometer measurements became impossible because the cavity aspect ratio exceeded the geometrical limits of the Dektak cantilever needle.

To estimate the time required for complete silicon removal, the measured etch rate in the (100) direction, shown in the bottom inset of Fig.~\ref{fig:koh_characterization}, was fitted using a third-order polynomial, expressed as $\mathrm{ER}_{(100)}(t) = 0.8856 + 2.08\times10^{-3}t - 1.2771\times10^{-5}t^2 + 1.5534\times10^{-8}t^3$, where $t$ is the etching time in minutes and $\mathrm{ER}_{(100)}$ is expressed in $\mu$m/min. The corresponding uncertainties of the fitted coefficients are $\pm0.0218$, $\pm3.7746\times10^{-4}$, $\pm1.9123\times10^{-6}$, and $\pm2.8994\times10^{-9}$, the polynomial coefficients have units of $\mu$m/min, $\mu$m/min$^2$, $\mu$m/min$^3$, and $\mu$m/min$^4$, respectively. Integration of the fitted function gives an estimated minimum etching time of approximately 8~h for a silicon thickness of $395~\mu$m, corresponding to the upper limit of the initial wafer thickness ($380\pm15~\mu$m). Since this estimate involves extrapolation beyond the measured time interval, the actual etching time was extended to 13~h to ensure complete silicon removal across the entire window area.

Representative SEM micrographs of the etched structures are presented in the upper part of Fig.~\ref{fig:koh_characterization}. Based on the results of the first iteration, a narrower range of backside window dimensions, from 490 to $540~\mu$m, was investigated in the second iteration. The aim was to identify the dimensions that provided a high yield of stable, free-standing films. The resulting structures were characterized by SEM, and the final film dimensions were fitted using a linear approximation (Fig.~\ref{fig:koh_characterization}, bottom). The error bars represent an estimated measurement uncertainty of approximately 1\% of the measured dimensions. Within the optimized parameter range, stable, square-shaped, free-standing $\text{Si}_3\text{N}_4$ films with characteristic dimensions below $70~\mu$m were reproducibly obtained. 

The final window dimensions predicted by the fitted etch-rate model are also shown as a green line in Fig.~\ref{fig:koh_characterization} (bottom). A difference between the calculated and measured dimensions is apparent. In particular, a linear fit to the experimental data yields a slope of 1.371 instead of the expected value of 1.0. This deviation reflects the non-linear etching kinetics. The initial reduction in the apparent etch rate may be associated with the formation and subsequent removal of the native oxide layer, while the later decrease in etching efficiency is consistent with restricted mass transport inside the deepening cavities. These effects make the prediction of the silicon breakthrough time more complicated than a simple estimate based on a constant etch rate. During this 13-hour etching process, the slow etching of the inclined (111) planes also resulted in lateral widening of the backside windows. Based on the literature etch rate of approximately $0.02~\mu$m/min, the expected increase in window width is about $38~\mu$m, corresponding to approximately $19~\mu$m on each side. 

Free-standing $\text{Si}_3\text{N}_4$ films with lateral dimensions of approximately $50 \times 50\ \mu\text{m}^2$ were fabricated on silicon substrates. Subsequently, nano-aperture arrays were milled into the $50\text{ nm}$ thin film using $\text{Ga}^+$ focused ion beam irradiation under conditions adapted from Yue et al.~\cite{Yue}. The center-to-center spacing between neighboring apertures ranged from 0.45 to $1\ \mu\text{m}$.

Although modern FIB systems can focus the $\text{Ga}^+$ ion beam to nominal spot sizes below $5\text{ nm}$, the fabricated nanopores are typically substantially larger than the nominal beam diameter~\cite{Zhou}. This behavior originates from the Gaussian-like beam intensity profile and the complex, simultaneous mechanisms of forward sputtering and material redeposition around the milled region. Consequently, FIB-fabricated nanopores often exhibit a truncated conical geometry rather than an ideal cylindrical profile. 

To systematically investigate the dependence of aperture dimensions on FIB processing conditions, the system was operated in sputtering mode with a $\text{Ga}^+$ ion beam energy of $30\text{ keV}$ and a probe current fixed at $1\text{ pA}$. The exposure time was varied from 0.1~s, 0.5~s, and 1.0~s up to 20~s with increments of 1.0~s. The milling process was controlled using specialized patterning software operating with predefined geometric and exposure parameters. To ensure precise spatial control across the structured area, the nanopores in a $40\ \mu\text{m}$ Field of View (FOV) using point exposure with a pixel dwell time of 10~$\mu$s.

Previous studies by Yue et al.~\cite{Yue} demonstrated that $\text{Si}_3\text{N}_4$ films can be milled through at aspect ratios approaching 5:1. Given the $50\text{ nm}$ thickness of our $\text{Si}_3\text{N}_4$ films, the selected FIB parameters enabled reliable fabrication of through-hole apertures within the characteristic nanometer-scale dimensional range required for superfluid weak-link experiments. 

\begin{figure}[htbp]
    \centering
    \includegraphics[width=0.48\textwidth]{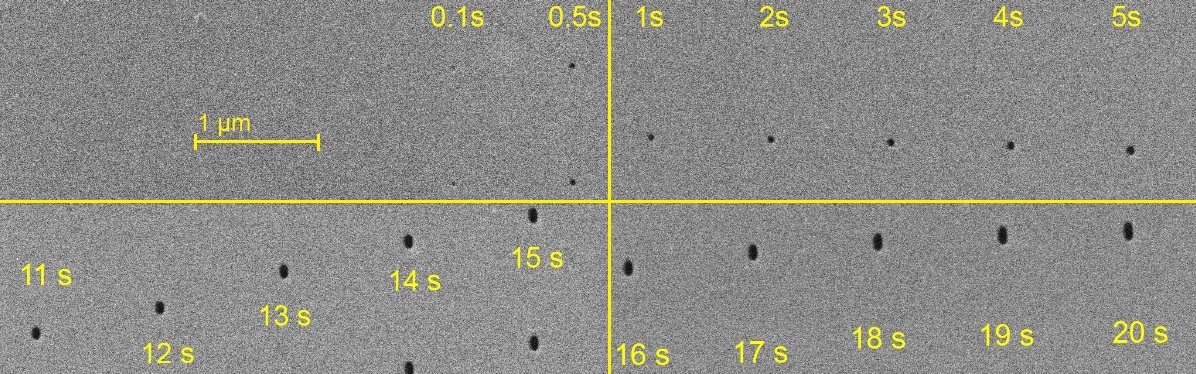}
    
    \caption{TESCAN LYRA3 SEM images obtained using the SE detector of nano-aperture arrays with $1\ \mu\text{m}$ spacing, illustrating the effect of FIB exposure time. Exposure increases from left to right and top to bottom: 0.1--0.5~s (top left), 1--5~s (top right), 11--15~s (bottom left), and 16--20~s (bottom right). Within each panel (except the first), individual rows correspond to incremental increases of 1~s in exposure time. The prolonged exposures (bottom panels) clearly illustrate the shifted positions and degradation of the aperture shape.}
    \label{fig:exposure_arrays}
\end{figure}

Fig.~\ref{fig:exposure_arrays} presents top-view SE-SEM images from the TESCAN LYRA3 of the aperture arrays fabricated with progressively increasing FIB exposure times under the optimized $40\ \mu\text{m}$ FOV regime. For short exposure times (0.1--5.0~s), the apertures remain nearly circular and slowly grow in diameter. However, for exposure times of 11~s and higher, which were milled first during the initial phase of sample instability, the aperture edges became distorted due to pronounced sample drift. This drift also shifted the final positions of the milled holes within the array, whereas shorter exposure times were executed later, after the sample position had stabilized. Therefore, the data points for exposure times above 10~s were excluded from the quantitative analysis and curve fitting.

Next step, all fabricated samples were examined using two distinct SEM instruments operating in several detection modes, including secondary electron imaging with both chamber-mounted and in-column (In-Beam) SE detectors, as well as transmitted electron (TE) imaging in bright-field (BF) and dark-field (DF) modes. SE imaging was used for preliminary top-view surface characterization, while transmitted electron imaging was employed to analyze the internal aperture geometry. In TE mode, electrons transmitted through the apertures were collected by a solid-state detector positioned directly beneath the sample, providing imaging conditions analogous to those in transmission electron microscopy (TEM). 

The BF and DF modes are defined by the angular selection of transmitted electrons. In BF mode, predominantly unscattered electrons passing through the nanoapertures are collected, resulting in a higher detected intensity than that obtained through the surrounding film and thereby providing high-contrast delineation of the aperture edges. In contrast, DF mode collects electrons scattered to higher angles within the film material, enhancing the visibility of nanoscale defects, edge roughness, and boundary gradients.

\begin{figure}[htbp]
    \centering
    \includegraphics[width=0.48\textwidth]{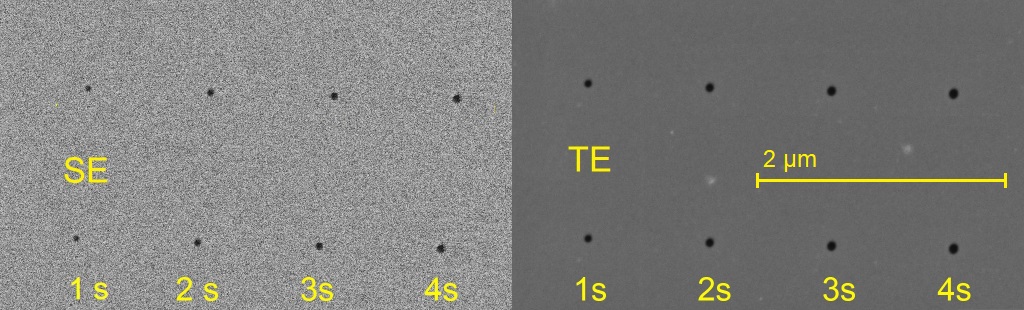}
    \caption{TESCAN LYRA3 SEM images of nano-aperture arrays fabricated with ion milling times ranging from 1 to 4~s (in 1~s increments) at a fixed spacing of $1\ \mu\text{m}$. A side-by-side comparison between the secondary electron imaging using a chamber-mounted SE detector (left panel) and transmitted electron (TE) imaging in the DF mode (right panel) demonstrates the structural geometry of the FIB-milled apertures.}
    \label{fig:sem_modes}
\end{figure}

\begin{figure}[htbp]
    \centering
    \includegraphics[width=0.48\textwidth]{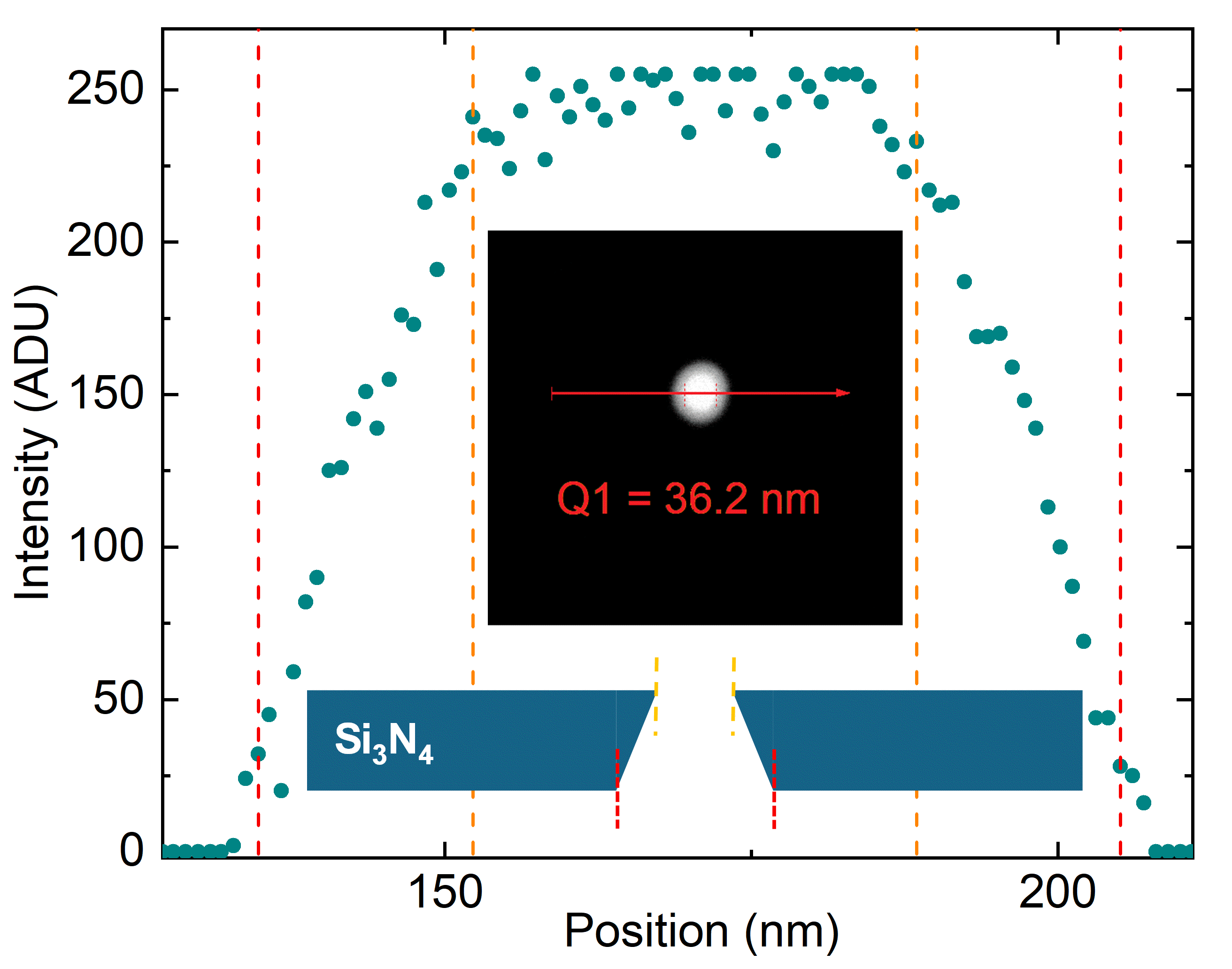}
    \caption{Intensity profile (intensity in ADU vs. position in nm) for a nano-aperture fabricated with an exposure time of 3~s, with the corresponding bottom-view TE-BF SEM image shown in the inset. The red dashed vertical lines indicate the top diameter of the aperture (ion bombardment entrance), while the orange dashed vertical lines represent the bottom diameter (ion exit plane).}
    \label{fig:BF_3s}
\end{figure}

\begin{figure}[htbp]
    \centering
    \includegraphics[width=0.48\textwidth]{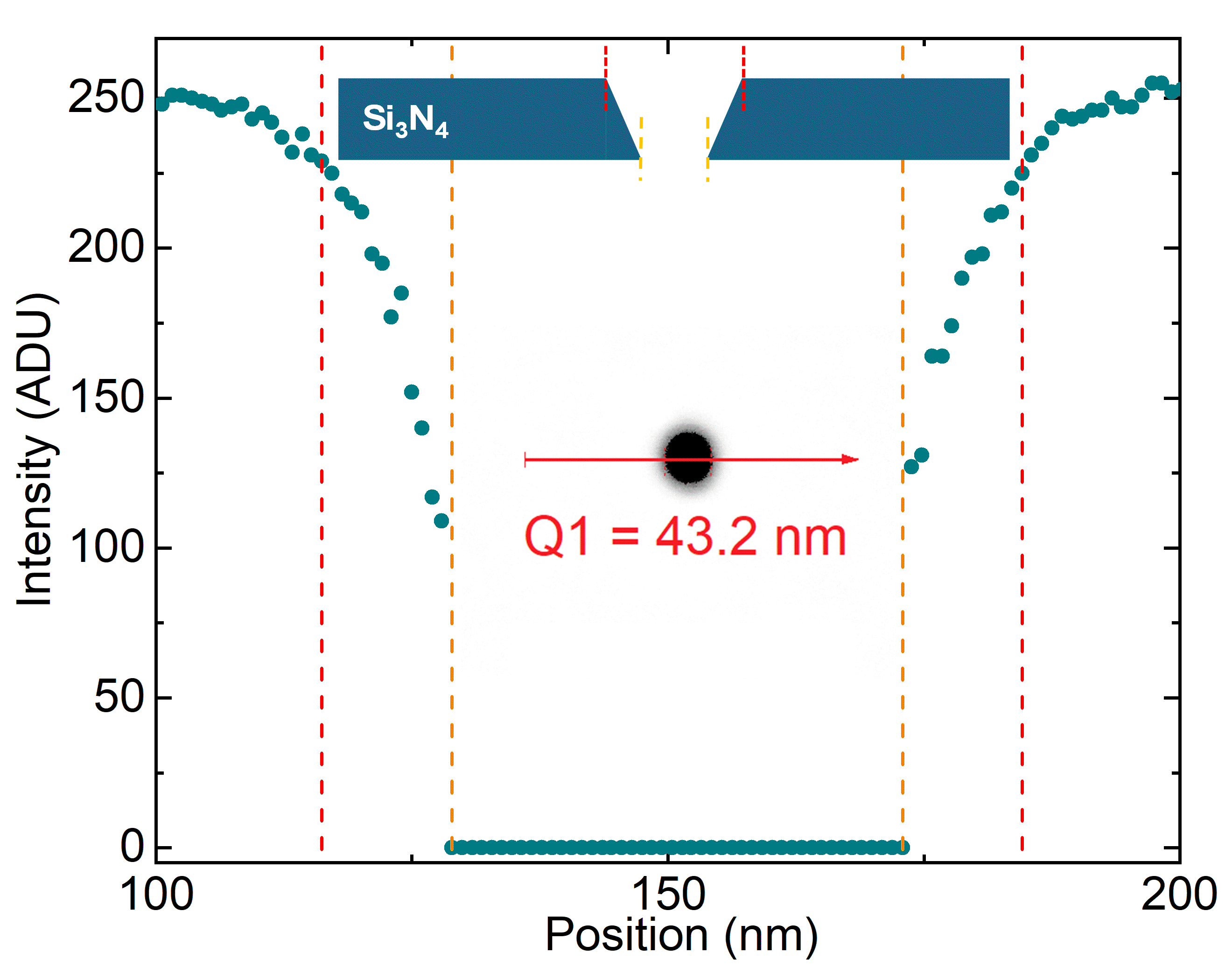}
    \caption{Intensity profile (intensity in ADU vs. position in nm) for a nano-aperture fabricated with an exposure time of 3~s, with the corresponding top-view TE-DF SEM image shown in the inset. The red dashed vertical lines indicate the top diameter of the aperture (ion bombardment entrance), while the orange dashed vertical lines represent the bottom diameter (ion exit plane).}
    \label{fig:DF_3s}
\end{figure}

\begin{figure}[htbp]
    \centering
    \includegraphics[width=0.48\textwidth]{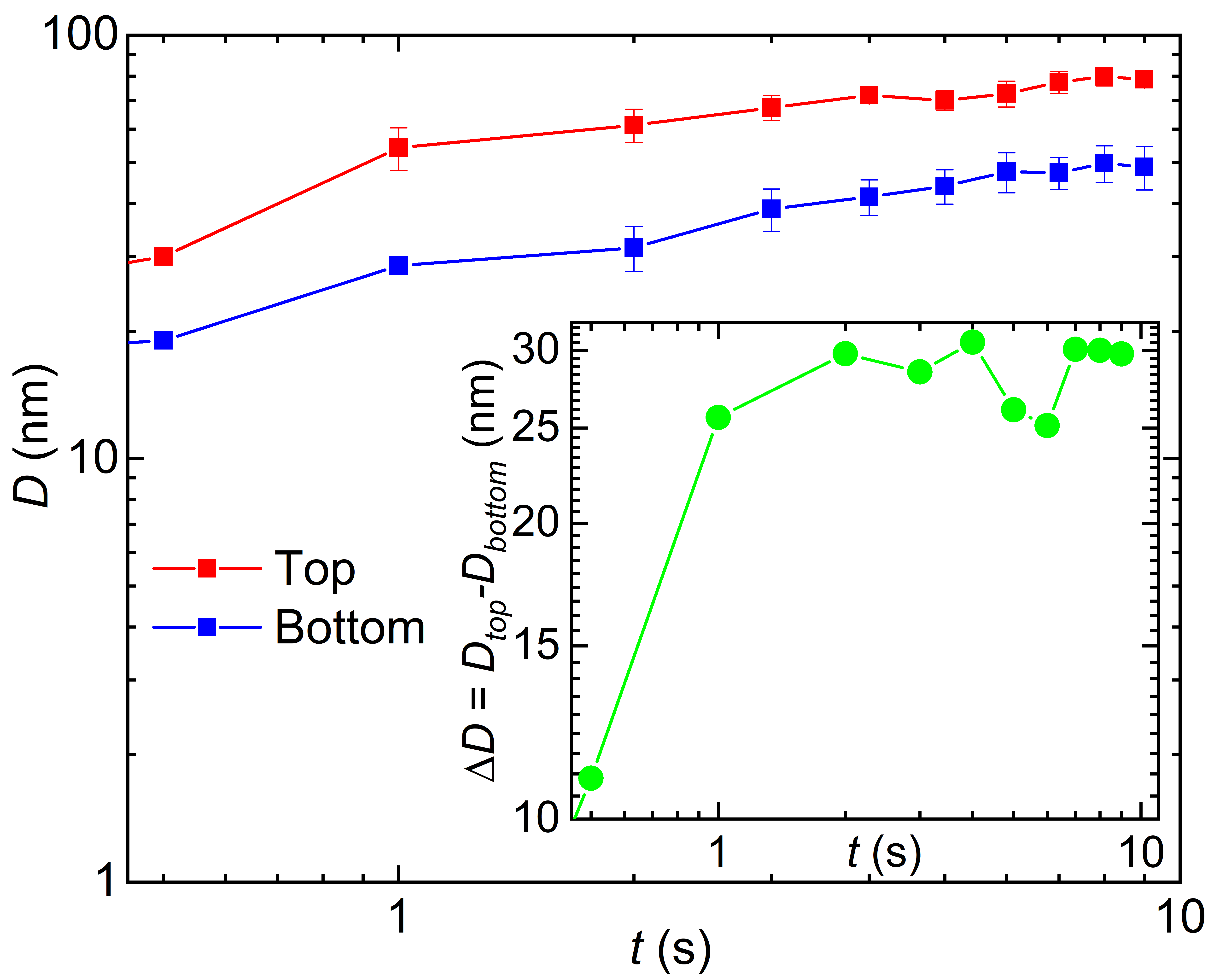}
    \caption{Dependence of aperture sizes on the FIB exposure time. Main panel: Separate curves for the top and bottom aperture diameters. The average hole size ($D$) is calculated from the BF and DF modes in top and bottom sample positioning, and the error bars represent the standard deviations from four measurements. Inset:  Absolute difference between top and bottom window diameters, defined as $\Delta D = D_{\text{top}} - D_{\text{bottom}}$.}
    \label{fig:milling_delta}
\end{figure}

\begin{figure}[htbp]
    \centering
    \includegraphics[width=0.475\textwidth]{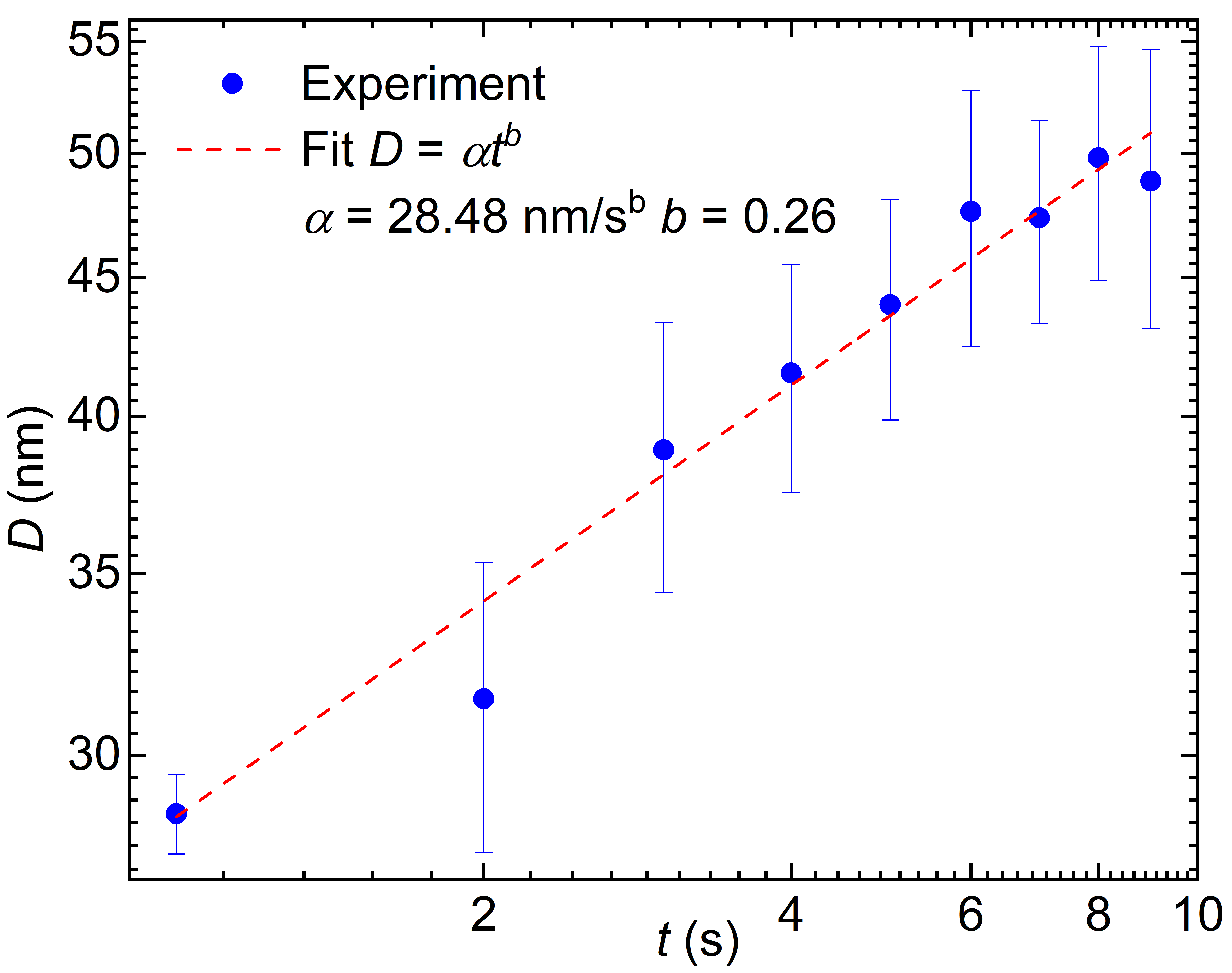}
    \caption{Aperture diameter as a function of the FIB exposure time measured with the TESCAN MIRA3 microscope. The fabrication process was performed using a $\text{Ga}^+$ ion beam at a current of approximately 1~pA and an acceleration voltage of 30~kV. The red dashed line represents the fit of the experimental data using the power-law function $D = \alpha t^b$.}
    \label{fig:diameter_dependence}
\end{figure}

Representative SEM images obtained using both microscopes in different modes are shown in Fig.~\ref{fig:sem_modes} and as insets in Fig.~\ref{fig:BF_3s} and Fig.~\ref{fig:DF_3s}. Consistent differences in the measured aperture diameters between the SE and TE modes were observed, confirming the conical profile of the FIB-milled channels. To precisely quantify this geometry, cross-characterization was performed using the TESCAN MIRA3 SEM by first measuring the apertures from the top side, and then flipping the sample to measure them from the bottom side in both BF and DF modes, yielding four independent measurements for each individual aperture. The sample standard deviation (using Bessel's correction, $n-1$) across these four datasets was used as the error bar for each data point on the graph. For visualization, the intensity profiles for the 3~s exposure time are presented in Fig.~\ref{fig:BF_3s} and Fig.~\ref{fig:DF_3s}. On these profiles, the vertical axis represents the relative intensity in Analog-to-Digital Units (ADU), which correspond to the raw digital brightness levels registered by the detector, while the horizontal axis indicates the spatial position in nanometers. The absolute structural deviation, defined as $\Delta D = D_{\text{top}} - D_{\text{bottom}}$, is presented in the inset of Fig.~\ref{fig:milling_delta}. Interestingly, this geometric deviation becomes independent of the exposure time after approximately 1~s of milling, stabilizing at a nearly constant value between 25 and 30~nm. For the 50~nm-thick $\text{Si}_3\text{N}_4$ film, this corresponds to a conical sidewall angle of approximately $14^{\circ}\text{--}17^{\circ}$ relative to the vertical axis. Crucially, $D_{\text{bottom}}$ represents the smallest diameter, which acts as the effective final aperture size governing the superfluid helium transport properties. The overall dependence of the aperture size on the FIB exposure time is summarized in Fig.~\ref{fig:diameter_dependence}.
 
Important to note, the mechanical drift of the sample along the vertical Y-axis is caused by the mandatory 55\({}^{\circ }\) stage tilt and insufficient fixation of the sample to the stub using carbon tape. At the very beginning of our test runs, we evaluated this drift rate to be as high as 6~nm/s. For a 20~s exposure, this results in a huge 120~nm displacement per pore, which heavily blurs the aperture into an oval shape. However, after waiting for about 40 minutes, the system stabilizes. The drift rate drops down to 0.8--1.0~nm/s. For later exposures around 8--10~s (pore sizes 60--80~nm), this stabilized drift has a negligible impact of less than 10 \% on the pore dimension, and it completely disappears visually at even shorter exposure times. For actual device fabrication, where we used a 70\(\times \)70 matrix with an exposure point of 1~s (35~nm pore size, 0.45~\(\mu \)m pitch) after stabilization for the entire 40-minutes, the single pores remain perfectly circular. At a constant 1~nm/s drift, the final row of this large array should theoretically shift by 3.6~\(\mu \)m. In reality, the observed total shift on the final chip was well under 2~\(\mu \)m. This directly proves that the drift continues to decay and slow down over time. For our superfluid weak-link experiments, such an accumulated row-to-row shift is not critical. The primary requirement is that the entire milled array successfully fits within the boundaries of the free-standing \(\text{Si}_3\text{N}_4\) film, which was fully achieved once the drift was properly stabilized.

To understand the underlying kinetics of ion-beam milling on ultra-thin films, the experimental data of the aperture diameter versus the FIB exposure time presented in Fig.~\ref{fig:diameter_dependence} were fitted using a power-law function: $D = \alpha \cdot t^b$, where $\alpha$ represents the amplitude factor, and $b$ is the kinetic exponent governing the lateral pore expansion over exposure time. The fitting of the nonlinear curve gave an amplitude factor of $\alpha = 28.48\text{ nm/s}^b$ and a notably low kinetic exponent of $b = 0.26$. This indicates a rapid saturation regime: the highly focused $\text{Ga}^+$ beam punches through the $50\text{ nm}$ thin $\text{Si}_3\text{N}_4$ film almost instantaneously. Once the through-hole is established, the majority of the primary ions pass directly through the open aperture without interacting with its sidewalls, resulting in reduced sputtering at the aperture edges and a progressively slower rate of lateral pore expansion.

\section{Conclusions}

In this work, free-standing 50-nm-thick $\text{Si}_3\text{N}_4$ films containing functional nano-aperture arrays for future SHeQUID applications were successfully fabricated using a combination of anisotropic KOH wet etching and FIB lithography.We demonstrated that the evolution of the characteristic inverted pyramidal cavities under the nitride mask exhibits a non-ideal scaling behavior. Experimentally, the relationship between the initial mask dimensions and the final released film size does not follow the ideal geometric scaling. This discrepancy proves that as the initial mask window expands, the lateral degradation and consumption of the bounding $\text{Si}(111)$ sidewalls become significant. Accounting for this effect allowed for the highly reproducible fabrication of stable, square-shaped, free-standing $\text{Si}_3\text{N}_4$ films with remarkably large lateral dimensions of $60 \times 60\ \mu\text{m}^2$.

On these films, reproducible sub-100~nm fabrication was achieved via FIB milling, yielding apertures with diameters ranging from 25 to 55~nm. SEM characterization revealed that the FIB-milled apertures exhibit a slightly conical geometry, with the top aperture diameter exceeding the bottom diameter by approximately 25-30~nm for exposure times above 1~s. Additionally, we identified a constant tool-induced vertical sample drift of $\sim$6~nm/s caused by the $55^\circ$ stage tilt and technical carbon tape used, which systematically decays below 1~nm/s after a 40-minute stabilization period and becomes negligible for short exposure times.

As a practical demonstration of this optimized design, a single-window chip was successfully produced. The device hosts a highly stable nano-aperture array with individual pore diameters of approximately $35~\text{nm}$, consisting of $70\times70$ apertures with a spacing of $0.6~\mu\text{m}$ and a film thickness of $50~\text{nm}$, providing a total effective open area of roughly $4.7~\mu\text{m}^2$. Crucially, in terms of the total geometric open area, this configuration exceeds the aperture-array geometry reported by Sato et al.~\cite{SatoPRB}, which contained $65\times65$ apertures with a nominal diameter of $30~\text{nm}$, a spacing of $3~\mu\text{m}$ and a membrane thickness of $50~\text{nm}$, corresponding to a total area of approximately $3~\mu\text{m}^2$, by a factor of approximately 1.6. This study provides a reliable methodology for producing high-quality weak-link arrays with an arbitrary number of windows, offering a promising platform for future investigations of the coherence of the observed superfluid phase slips. For future implementations, integrating a surface metallization step represents a promising route to further reduce and control the final nanopore dimensions while simultaneously serving as an integrated electrode to electrostatically induce and detect membrane motion. A broader comparison of the geometrical parameters and fabrication methods of previously reported superfluid weak-link devices and the present structure is provided in Table~\ref{tab:weak_link_comparison}.

\begin{table}[htbp]
    \centering
    \caption{Comparison of the geometrical parameters and fabrication methods of superfluid weak-link devices reported in previous studies and in the present work.}
    \label{tab:weak_link_comparison}
    \renewcommand{\arraystretch}{1.2}
    \resizebox{\columnwidth}{!}{%
    \begin{tabular}{lcccc}
        \hline
        \textbf{Parameter} &
        \textbf{Ref.~\cite{Varoquaux1987, Sudraud}} &
        \textbf{Ref.~\cite{SatoPRB, Hoskinson2005, HoskinsonPRB}} &
        \textbf{Ref.~\cite{Zhao}} &
        \textbf{This work} \\
        \hline
        Aperture type & Slit & Circular & Circular & Circular \\
        No. of apertures & 1 & $65 \times 65$ & Not specified & $70 \times 70$ \\
        Aperture diameter & -- & $\sim 30$ nm & $\sim 60$ nm & $\sim 35$ nm \\
        Aperture dimensions & $0.3 \times 5$ $\mu$m & -- & -- & -- \\
        Pitch & -- & $3$ $\mu$m & $\sim 3$ $\mu$m & $0.45$ $\mu$m \\
        Film thickness & $7.5$ $\mu$m & $50$ nm & Not specified & $50$ nm \\
        Total open area & $1.5$ $\mu$m$^2$ & $\sim 3$ $\mu$m$^2$ & Not determined & $\sim 4.7$ $\mu$m$^2$ \\
        Fabrication & FIB & E-beam lithography & Not specified & FIB \\
        \hline
    \end{tabular}%
    }
\end{table}

\begin{acknowledgments}
The authors gratefully acknowledge the CzechNanoLab project LM2023051, funded by the Ministry of Education, Youth and Sports of the Czech Republic (MEYS CR), for providing access to research infrastructure.
\end{acknowledgments}

\section*{Statements and Declarations}

\subsection*{Funding}
This work was supported by the Grant Agency of Charles University (GA UK), project No. 419225, and by the Grant Agency of the Czech Republic (GACR), project No. 24-12253S.

\subsection*{Competing Interests}
The authors have no relevant financial or non-financial interests to disclose.

\subsection*{Ethics declaration}
Ethics declaration: not applicable.

\section*{Data Availability Statement}
The data that support the findings of this study are available from the corresponding author upon request.
\bibliographystyle{aipnum4-1}
\bibliography{references} 

\end{document}